\documentclass[floatfix,
  aip,
  amsmath,amssymb,
  reprint
]{revtex4-1}

\usepackage{graphicx}%
\usepackage{bm}%
\usepackage{booktabs} %

\usepackage[utf8]{inputenc}
\usepackage[T1]{fontenc}
\usepackage{mathptmx}
\usepackage{etoolbox}
\usepackage{hyperref}

\newcommand{\RSC}{\ensuremath{\mathrm{RSC}}}
\newcommand{\tbd}[1]{}
\DeclareRobustCommand{\missing}[1]{\ifhmode\unskip\fi}%
\newcommand{\real}[1]{#1}
\newcommand{\measuredtag}{}

\begin{document}
\raggedbottom

\title{VQuEST: A Benchmarking Protocol for Optimizing Quantum Circuit Compilation}

\newcommand{\quantufaiAddress}{}

\author{Thomas A. Searles}
\email{tsearles@uic.edu}
\affiliation{Department of Electrical \& Computer Engineering, University of Illinois Chicago, Chicago, IL 60607, USA}

\author{Thomas DeSouza}
\email{tdesouza@quantufai.com}
\affiliation{QuantufAi, Inc., \quantufaiAddress}

\author{Ryan Thomas Glasser}
\email{rglasser@quantufai.com}

\affiliation{QuantufAi, Inc., \quantufaiAddress}
\affiliation{Department of Physics \& Engineering Physics, Tulane University, New Orleans, Louisiana 70118, USA}

\date{\today}

\begin{abstract}
Evaluating quantum circuit optimizers on noisy hardware is confounded by calibration changes, differences in qubit placement, and gates added by routing. Here, we introduce a five-step, same-job hardware benchmarking protocol, VQuEST, that verifies every output circuit, quantifies gate counts with open-source tools, executes the jobs on hardware, separates the measured gain by stage, and tests how well a per-gate error model fitted to the baseline predicts it. We apply the protocol to an optimizer, QuantufAi's QoreIQ, on five circuits of 4 to 10 qubits and four IBM Heron processors. The optimizer's programs achieved higher success rates than the highest transpiler optimization level in Qiskit (Level 3) in all 25 comparisons, by 38.8 percentage points on average, of which 26.2 came from the rewrite and 12.6 from gate reduction after compilation. A per-gate error model fitted only to Qiskit's programs (effective error 0.29--0.56\% per two-qubit gate) predicted the optimizer's success with a median observed-to-predicted ratio of 0.97.  The protocol needs only an optimizer's output, so it can be reused for any optimizer and provider.  To this end, we also demonstrate its efficacy on Rigetti \textit{Cepheus-1-108Q} and IQM \textit{Emerald} hardware with gains on the order of 36.8 and 48.4 percentage points,  respectively.  
\end{abstract}

\maketitle
\begin{figure*}
\includegraphics[width=1.0\linewidth]{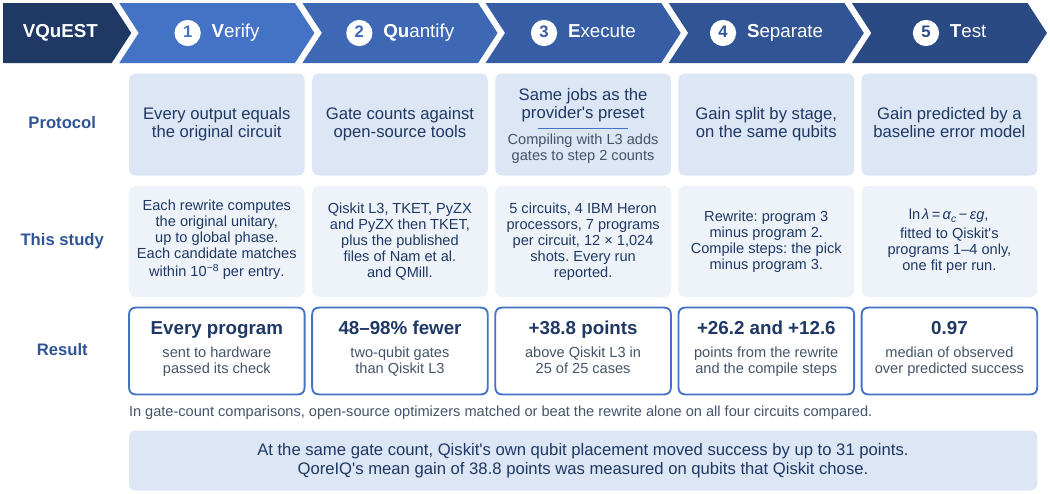}
\caption{\label{fig:protocol}\textbf{A five-step benchmarking protocol for  AI circuit optimizers on hardware}. Top row: the five steps -- verify, quantify, execute, separate, test. Second row: the rule each step sets for any optimizer. Third row: what this study did at that step, for QuantufAi's pipeline. Bottom row: what the step found. Counts and gains are for the five runs. L3: Qiskit optimization Level~3. Programs 1--7 are defined in Fig.~\ref{fig:design}a. The bar at the foot gives what the per-gate model of step~5 does not capture (Fig.~\ref{fig:place}).}
\end{figure*}

\section{Introduction}
Access to quantum computing has expanded with the growing number of quantum processing units (QPUs) available over the cloud. By early 2024 about 2{,}800 publications had used IBM Quantum cloud systems~\cite{AbuGhanem2025}, and national laboratories are integrating such processors into scientific high-performance computing~\cite{Beck2024}. In these noisy intermediate-scale quantum  (NISQ) QPUs~\cite{Preskill2018}, hardware limitations create a substantial gap between theoretical algorithmic performance and experimental execution fidelity, with errors compounded by increasing circuit depth and crosstalk~\cite{Sarovar2020}. Importantly, device properties also change over time, and providers track them through regular calibration~\cite{Dasgupta2024,Wu2026}. A compiler works from the calibration data available when it runs, so a fair comparison of compilers has to give every program the same data and the same device state.

Two independent levers decide what a circuit returns on such hardware, namely how the circuit is written and which physical qubits run it. For the first, phase-polynomial and ZX-calculus optimizers cut two-qubit gates while preserving the unitary~\cite{Amy2014,Nam2018,Kissinger2020}, and equivalence checkers confirm preservation~\cite{Burgholzer2021,Hietala2021}. The second lever takes advantage of differences in qubit quality through noise-adaptive and variability-aware mapping~\cite{Murali2019,Tannu2019} and calibration-aware remapping~\cite{NationTreinish2023}.  Qiskit itself uses calibration data to guide circuit placement~\cite{Qiskit2023,JavadiAbhari2024}.

To date, hardware studies have measured one lever at a time, and gate-count optimizers are often judged by counts rather than by hardware success. Additionally, the provider's preset remains the working default.   A recent thousand-qubit optimization study on two of the QPUs used here found that, with the Qiskit optimization Level~3 (L3, our benchmark), the transpiled two-qubit depths were \real{1.7} to \real{3.1} times the corresponding logical depths~\cite{Liaqat2026}. Thus, a single platform that improves the preset would help practitioners run circuits with the provider’s toolkit without implementing every published optimizer. Ideally, it would allow researchers to achieve high-fidelity results on existing processors without significant hardware changes, error correction, or error mitigation strategies.

As computing resources advance, artificial intelligence (AI) has emerged as a potential tool for circuit optimization, the first lever. In 2024, a learning-based optimizer trained by reinforcement learning cut gate counts on the benchmark set of Nam \emph{et al.}~\cite{Nam2018} and scored its circuits by a fidelity modeled from calibration data~\cite{Li2024Quarl}. Additionally, AI agents with frozen verifiers reduce the compilation cost by up to 73\%~\cite{Crichigno2026}, language models with evolutionary search reduce Toffoli and qubit counts in seven of eight tasks~\cite{Gu2026}, and agent compilation has been verified for circuit families that can be verified classically~\cite{Khattar2026}. Most recently, a ZX-calculus optimizer developed with a team of language-model agents reported about 28\% fewer two-qubit gates and 57\% fewer T gates on 131 circuits of up to 8{,}192 qubits, using no hardware information~\cite{Zhang2026LuWu}, and a learned optimizer on ZX-diagrams reported gate-count reductions on random circuits~\cite{chen2026zxrl}. These gains are compiled resource counts or modeled fidelities.  A recent review of reinforcement learning for circuit optimization explicitly calls for ablations, consistent comparison protocols, and runs on real hardware, and notes that the gap between simulation and hardware is still poorly characterized~\cite{Kundu2026}. To our knowledge, how the gains carry through placement and noise to the share of correct answers on a QPU has yet to be measured.

Here, we set out a protocol for that measurement and apply it to a commercially available optimizer. The protocol has five steps as shown in Fig.~\ref{fig:protocol}. First, every output is checked equal to the original circuit, and an output that fails never counts as a win. Second, its gate counts are compared, from the same starting form, with open-source optimizers such as Qiskit, TKET and PyZX and with published optimized circuits, on a public benchmark set such as that of Nam \emph{et al.}~\cite{Nam2018}. Third, its programs run on hardware beside the provider's strongest preset in the same jobs. Fourth, the gain is split by stage on the same qubits, so each stage is credited only with what it adds. Fifth, a per-gate error model fitted to the baseline's programs alone predicts the new programs' success, so any gain beyond gate count shows as a departure from the model.

We apply the protocol on hardware with QoreIQ, QuantufAi's Quantum Intelligence Engine (hereafter QuantufAi's pipeline), which couples two steps usually left to separate tools. It rewrites a circuit into a form checked equal to the original unitary, then removes further two-qubit gates from the compiled program, on the qubits Qiskit chose, so it cannot gain by picking a favorable set of qubits. The platform is proprietary and its method is not disclosed, but the programs it produced can be checked and run, and the protocol asks for nothing more. The comparison was fixed before the runs. Qiskit's Level~2, L2, preset on the original circuit is the baseline, its L3 preset on the same circuit is the benchmark, and its L3 preset given the AI-rewritten circuit shows what the rewrite alone gives. All of these programs run in the same hardware jobs as QuantufAi's pipeline, so every program meets the same device state and the comparison isolates compilation. The rule that picks the platform's program and the per-run test were also fixed in advance. Because calibration data can change between compilation and execution, we record for each run whether they did, as a possible confounder of the comparison.

Applied to five circuits of 4 to 10 qubits on four 156-qubit IBM Heron processors, the five steps gave five results. (Step~1) Every rewrite was checked against the original unitary, and every program sent passed the pipeline's own check on every measured input. (Step~2) QuantufAi's pipeline used fewer two-qubit gates than L3 on every circuit, given either the original or the rewritten circuit, removing \real{48--98\%} of the benchmark's.  (Step~3) Its programs returned the correct answer more often than the benchmark in all \real{25} run--circuit cases, by \real{38.8} points on average. Against the benchmark its median rose on a 10-qubit adder from \real{41.8\%} to \real{71.7\%} and on the held-out circuit from \real{53.7\%} to \real{81.1\%}. In repeat runs on two QPUs, the fewest-gate pick had a lower mean than L3 given the rewrite on the adder, each time in a run where the calibration data had changed after compilation. (Step~4) Its programs also returned the correct answer more often than Qiskit given the rewrite in \real{23 of 25} cases, so the second stage adds to what the rewrite gives. (Step~5) A per-gate error model fitted only to Qiskit's programs predicts this gain, so the removed gates explain it. 

What the model misses is placement, the second lever, which moved Qiskit's success by up to \real{31} points at the same gate count. A rule that picks each side's program by measurement, written after six runs were read, favored the platform's program on all five circuits of the one run it was written for. However, we note that we did not test circuits with a thousand qubits, so it remains unclear whether comparable reductions hold at that scale. Nonetheless, the results associate AI-driven circuit optimization with higher measured success on operational QPUs using qubits selected by Qiskit.

Importantly, the protocol also answers the three requests of the review in Ref.~\onlinecite{Kundu2026}. The two stages are measured apart against matched Qiskit controls, one comparison protocol is fixed before the runs, and the runs are on hardware, where a model fitted to Qiskit's programs alone measures how far gate counts carry to success. The same design can be reused to judge any new AI-based circuit optimizer.  And, as a result, we performed measurements on Rigetti \textit{Cepheus-1-108Q} and IQM \textit{Emerald} hardware.

\section{Methods}
\begin{figure}[t!]
\centering
\includegraphics[width=\columnwidth]{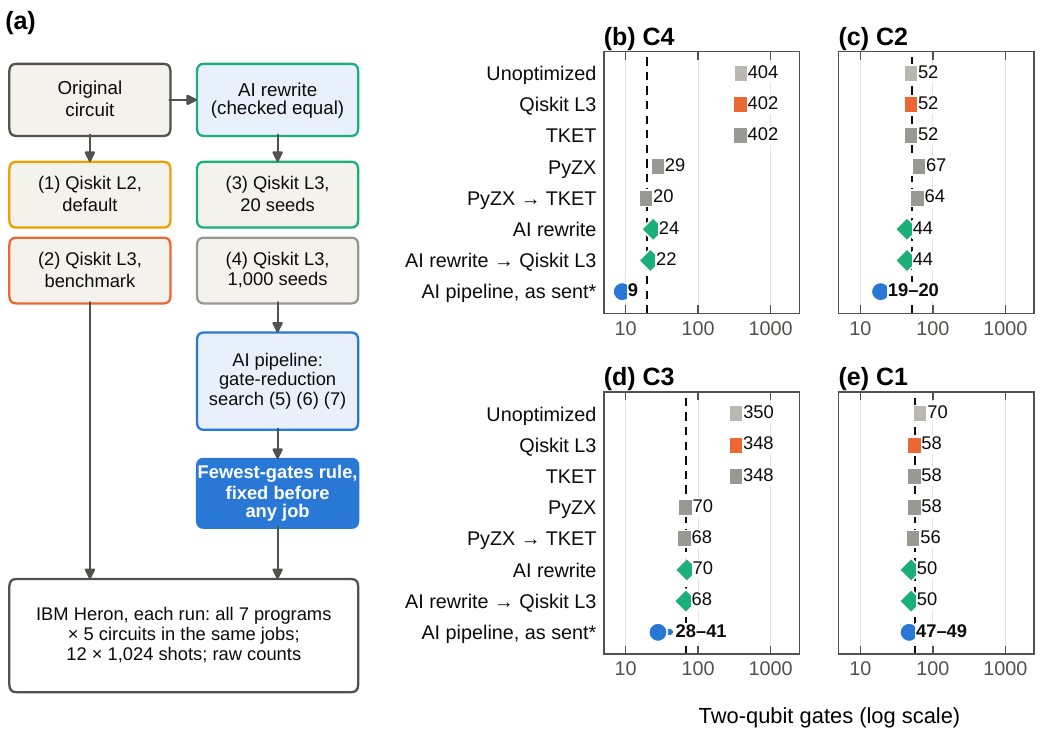}
\caption{\label{fig:design}\textbf{Steps 1 and 2: study design and two-qubit gates removed.} (a) Each run compiles the original circuit with Qiskit Level~2 (L2, program~1) and Level~3 (L3, program~2, the benchmark), and the AI rewrite at L3 with 20 and 1{,}000 seeds (programs~3 and~4). A gate-reduction search on the same qubits makes candidates~5--7, and a rule fixed in advance picks the one with the fewest two-qubit gates. (b)--(e) Two-qubit gates on C4, C2, C3 and C1, log scale. Squares are the original and its outputs from Qiskit L3 (best of 20 seeds), TKET~\cite{Sivarajah2020} with swaps off, PyZX~\cite{Kissinger2020} and PyZX then TKET. Diamonds are the AI rewrite, as given and after Qiskit L3. These counts are before routing, in \{CX, Rz, Rx, H\} (Qiskit~2.6.2, pytket~2.18.5, PyZX~0.10.8), and each matches the original unitary up to global phase. Circles, in the row marked with an asterisk, are the program sent to IBM, after routing, with its range over five runs. Gate counts are exact, so no other point has a bar. The dashed line marks the best tool shown, and a wider set of tool settings reaches 10, 44, 58 and 39 on C4, C2, C3 and C1 (Table~S17). On C1, the published outputs of Nam \emph{et al.} and QMill have 50 and 36 (Sec.~\ref{sec:gates}). Values are in Table~S12.}
\end{figure}

\subsection{Circuits}
\begin{table}[b!]
\caption{\label{tab:bench}\measuredtag Circuits and two-qubit gates as sent on IBM, with one value when all five runs agree. L3 is Qiskit optimization Level 3, orig.\ the original circuit and RW the AI rewrite. $^\ast$held-out (Sec.~II\,A). As published, \RSC\ has 69 two-qubit gates.}
\begin{ruledtabular}\footnotesize\setlength{\tabcolsep}{3pt}
\begin{tabular}{lcccc}
Circuit & Answer & L3, orig. & L3, RW & AI pipeline\\
\hline
C3 & \real{\texttt{011}} & \real{569} & \real{105} & \real{28--41}\\
C4 & \real{\texttt{111}} & \real{546} & \real{30} & \real{9}\\
C2 & \real{\texttt{1111}} & \real{77} & \real{55} & \real{19--20}\\
C1 & \real{\texttt{0101010001}} & \real{94} & \real{70--71} & \real{47--49}\\
\RSC$^\ast$ & \real{\texttt{01110}} & \real{147} & \real{142} & \real{33--38}\\
\end{tabular}
\end{ruledtabular}
\end{table}
Five circuits were run (Table~\ref{tab:bench}), each with one right answer and consisting of 3 to 10 bits, fixed before the runs. Four of the circuits, C1--C4, were used to develop the pipeline. C1 is the 10-qubit adder vbe\_adder\_3 from the benchmark set of Nam \emph{et al.}~\cite{Nam2018}, of the Vedral--Barenco--Ekert type~\cite{Vedral1996}, with its inputs fixed by X gates on qubits 0, 2, 4, 6 and 8. C2 is the four-qubit Grover search circuit of MQT Bench 2.3.0~\cite{Quetschlich2023}. C3 and C4 are lookup-search circuits from a family generated for this study. Each is a Grover search~\cite{Grover1996,Boyer1998} over eight addresses whose oracle is a table lookup~\cite{Babbush2018}. Both have three address qubits, with two data qubits in C3 and one in C4. Only the address bits are scored, and in the ideal circuits the data bits always return to zero. Right answers are written in Qiskit's bit order, the last classical bit first. The fifth, \RSC, was selected from a short list that the pipeline developers drew up. It is the public five-qubit benchmark circuit aj-e11\_165 of RevLib~\cite{Wille2008}, taken as the OpenQASM file released with the mapping method of Zulehner \emph{et al.}~\cite{Zulehner2019}. By QuantufAi's statement, \RSC\ was not used to develop the pipeline and was not run on hardware before the other four circuits. The gate-reduction step joined the compared pipeline only after \RSC\ was chosen, and then its time limits increased due to \RSC.

\subsection{Step 1: QuantufAi pipeline and equivalence checks}\label{sec:pipeline}
In the first of two pipeline stages, QuantufAi's platform rewrites the circuit into a fixed file before any runs. A gate-reduction search then takes a Qiskit Level-3 (L3) compile of the rewrite and lowers its two-qubit gate count, producing candidates 5--7 (Fig.~\ref{fig:design}a). Each candidate keeps the qubits of the Qiskit program it starts from (program~3, or program~4 for candidate~6), so the IBM comparison uses Qiskit's placement and the pipeline does not choose a favorable set of qubits. Every rewrite computes the same unitary as its original up to a global phase. We checked C1--C4, and the intake record gives the same for \RSC. A candidate is only accepted if it passes the QuantufAi pipeline's own whole-unitary check, otherwise the pipeline falls back to its default program.  To pass, a candidate must match the rewrite on every measured input within $10^{-8}$ per matrix entry. The search ran with limits of 21{,}600\,s for the builder and 7{,}200\,s per circuit, set before the runs.

\subsection{Step 2: gate counts against open tools}
Each original circuit, measurements removed, was optimized without a device by Qiskit Level 3 (fewest two-qubit gates of 20 seeds), TKET's full peephole optimization~\cite{Sivarajah2020}, PyZX's full reduction with circuit extraction~\cite{Kissinger2020}, and PyZX followed by TKET. The AI rewrite was counted as given and after Qiskit Level 3. Every output and every rewrite was checked to compute the original unitary up to a global phase. Counts are CX gates after rebasing to $\{$CX, $R_z$, $R_x$, H$\}$, before routing (Qiskit~2.6.2, pytket~2.18.5, PyZX~0.10.8). The pipeline's programs as sent on IBM are routed and are given for comparison. On C1 we also counted the published outputs of Nam \emph{et al.}~\cite{Nam2018} and of QMill~\cite{QMill2025} and checked each against the original unitary. We also ran 27 settings of five open-source tools on the same four circuits, adding BQSKit~\cite{BQSKit2021} and GUOQ~\cite{Xu2025GUOQ}. We recounted every output and checked it against the original unitary (supplementary Table~S17). Values are in supplementary Table~S12.

\subsection{Step 3: the seven programs}
Each run sent seven programs per circuit (Fig.~\ref{fig:design}a). Program 1 is Qiskit's Level-2 (L2) preset, its default, on the original circuit. Program 2 is Qiskit's L3 preset on the original circuit, the benchmark. Program 3 is Qiskit L3 on the AI rewrite, and program 4 is the same with 1{,}000 seeds, which bounds what more seed search buys. Programs 5--7 are the pipeline's candidates. Programs 1--3 took the result with the fewest two-qubit gates of 20 seeds, compiled with Qiskit 2.6.2 and qiskit-ibm-runtime 0.52.0~\cite{Qiskit2023,JavadiAbhari2024} in the IBM calibration read at the start of each run. The pipeline's program was picked before any job by the \emph{fewest-gates rule}, filed in advance, which takes the candidate with the fewest two-qubit gates.

\subsection{Step 3: devices and runs}
We used four 156-qubit IBM Heron processors, \textit{ibm\_fez}, \textit{ibm\_marrakesh}, \textit{ibm\_kingston} and \textit{ibm\_pittsburgh}~\cite{Chamberland2020,IBMPitt}, each compiled on the calibration data IBM had published at the start of the run, with the median date of those data within 36\,h of compilation in every run. Each run sent all seven programs of each of five circuits in the same jobs, 12 repeats of 1{,}024 shots, so all met the same calibration in the same minutes. For each run we also recorded whether IBM's calibration data changed between compilation and the jobs, a possible confounder of the comparison (supplementary Table~S1). Counts are raw, with no error mitigation~\cite{Bravyi2021,Nation2021}. The plan counts five runs, the first on each machine and \textit{ibm\_kingston}'s second. The two \textit{ibm\_kingston} runs were ordered with the other results known, so every count is also given without them. Four further runs are reported in full, for 45 run--circuit cases in all. When candidate 5 or 7 is picked, the gap to program~3 compares two programs on the same qubits. On C3, C4 and C2, program~4 compiled to program~3 itself. Three circuits also ran, with unequal resources and no test, on Rigetti's 108-qubit \textit{Cepheus-1-108Q} and on IQM's 54-qubit \textit{Emerald} (supplementary Sec.~S3).

\subsection{Step 3: metric and per-run test}
The metric is \emph{percent right}, the raw share of shots returning the right answer, and a \emph{gap} is the mean per-repeat difference over the 12 repeats, in percentage points. The test fixed before the runs is a two-sided exact sign-flip test on the 12 differences, Holm-adjusted~\cite{Holm1979} within each group of comparisons in a run (supplementary Sec.~S10). ``Reads higher'' requires a mean gap $\ge2.0$ points, a positive difference in $\ge9$ of 12 repeats and an adjusted $p<0.05$. ``Reads lower'' requires a negative mean gap and $p<0.05$. Otherwise the verdict is ``no difference shown''. A verdict speaks of one run on its qubits. For two equal programs on the same qubits, the test returns a false ``reads higher'' in \real{15.1--16.4\%} of comparisons, so no claim rests on a single cell (supplementary Sec.~S10). The summaries in all runs were chosen after seeing the data, and the supplementary Table~S15 gives the status of each analysis.

\subsection{Step 4: split of the gain}
Because the programs of a repeat ran in the same job, differences are taken within each repeat. The rewrite part is program~3 minus program~2, which differ only in the circuit Qiskit is given. The compile part is the pick minus program~3. Program~3 cancels, so the two parts add exactly to the total.

\subsection{Step 5: noise model}\label{sec:noiseprotocol}
To ask whether gates removed account for the gain, we use the global-depolarizing picture that underlies cross-entropy and fidelity benchmarking and depolarizing-noise mitigation~\cite{Boixo2018,Arute2019,Dalzell2024,Urbanek2021,Vovrosh2021}. In that picture the measured distribution is $P(x)=\lambda P_{\rm ideal}(x)+(1-\lambda)2^{-n}$ over the $n$ answer bits. With a single right answer $r$, the signal weight is
\begin{equation}
\label{eq:lambda}\lambda=\frac{P(r)-2^{-n}}{1-2^{-n}}.
\end{equation}
A constant per-gate error $\varepsilon$ gives $\lambda=e^{\alpha_c}e^{-\varepsilon g}$, where $g$ is the two-qubit gate count and $\alpha_c$ absorbs everything specific to circuit $c$, such as its single-qubit gates, readout, idling and any ideal success below one. The rewrite and every candidate share the original's ideal output distribution, so to first order they share $\alpha_c$. For each run we fit
\begin{equation}
\label{eq:fit}\ln\lambda_{c,k}=\alpha_c-\varepsilon\, g_{c,k}
\end{equation}
by weighted least squares to Qiskit's programs 1--4 \emph{only} (weights from binomial variance, with four programs at $\lambda\le0.01$ excluded), then predict the pipeline's $\lambda$ from its gate count. Global depolarization also predicts that wrong outcomes are uniform, which we test with the total-variation distance (TVD)~\cite{Fuchs1999} of each program's wrong outcomes from uniform. Supplementary Sec.~S10 gives the bootstrap and sampling details.

\begin{figure}[t]
\centering
\includegraphics[width=\columnwidth]{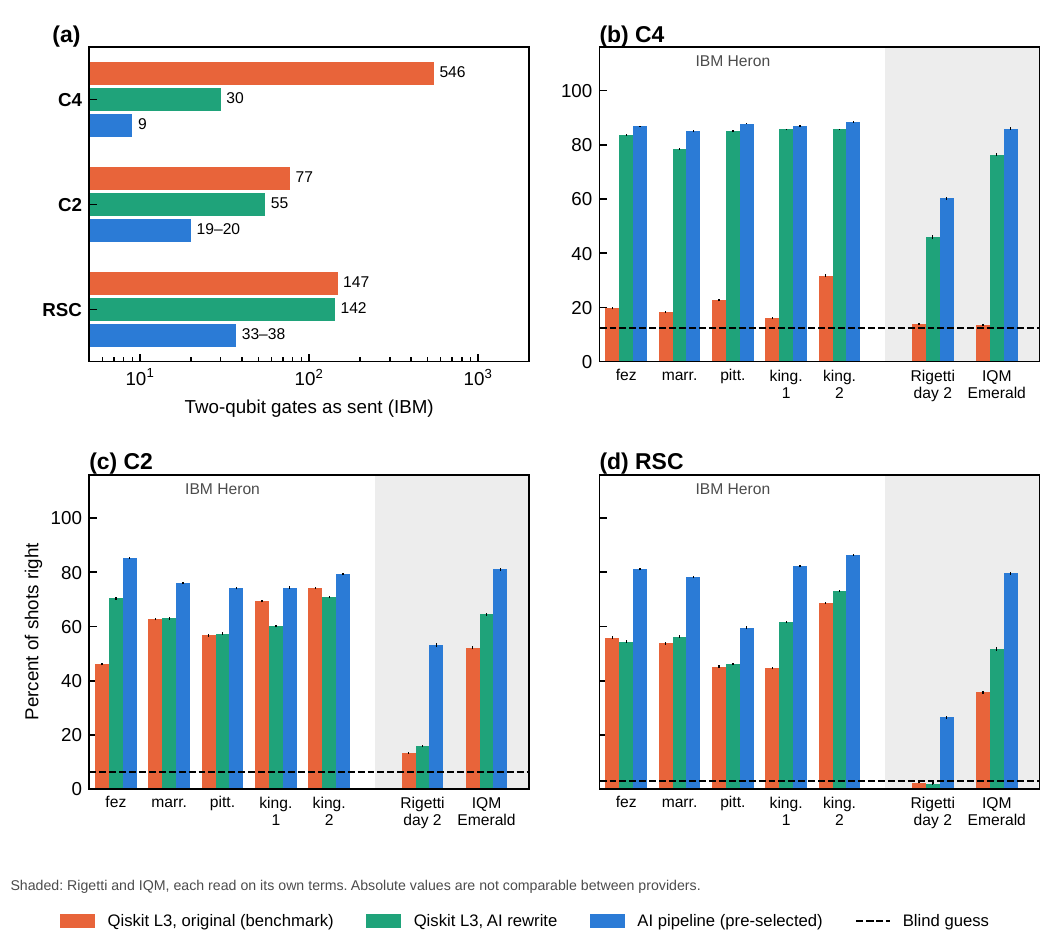}
\caption{\label{fig:success}\textbf{Step 3: gates removed and success on C4, C2 and \RSC.} (a) Two-qubit gates as sent on IBM by Qiskit Level 3 (L3) on the original circuit (orange), Qiskit L3 on the AI rewrite (green) and the pipeline's pre-selected program (blue), as the median over the five  runs with the range where runs differ. (b)--(d) Percent of shots right for the same three programs.  Each IBM run has 12{,}288 shots per program, with binomial $1\sigma$ bars of at most \real{0.45} points, drawn as the black tick on top of each bar in (b)--(d) and small at this scale. Figures~\ref{fig:gaps}--\ref{fig:place} give 95\% intervals instead. Rigetti \textit{Cepheus-1-108Q} on day 2 ran with 6{,}144 shots per program, and on C4 and C2 Qiskit L2 and L3 on the original were one program there. IQM \textit{Emerald} also ran with 6{,}144 shots per program and 5{,}120 for the pipeline on C2. There Qiskit L3 on the rewrite and the pipeline each ran on the qubits its own test runs chose. On C4 Qiskit L2 and L3 on the original were one program. \RSC\ on IQM was read on a third attempt, after C4 and C2 were read, and is excluded from the conclusions. The dashed line is a blind guess (1/8, 1/16, 1/32). Within a cluster the programs ran in the same jobs. Across clusters machine, calibration and placement differ. The shaded Rigetti and IQM sessions are each read on their own terms. Absolute success rates are not comparable between providers, whose processors, native gates, compilers and resources differ. The C4 and C2 Rigetti sessions were run after \RSC's result was seen, because those circuits were expected to read well. Every circuit and program, with Rigetti's own compiles, is in supplementary Fig.~S2.}
\end{figure}

\subsection{Study conduct and AI assistance}\label{sec:agents}
QoreIQ™ trained on frontier models, using Q-RAG™, inside the platform evaluated here, prepared, sent and logged every run, checked the counts and plotted the figures on the study lead's instruction. Every order to run was the study lead's. Supplementary Table~S11 lists every rule or choice they drafted. All raw hardware shot counts, compilation outputs, and deterministic analysis scripts are archived on Zenodo so that every figure and statistical verdict can be independently reproduced.

%AI agents (Anthropic's Claude, run through the Claude Code tool), separate from the platform evaluated here, 

Each part of this section is detailed further in supplementary Sec.~S10. The next section presents the results.

\section{Results}

\subsection{Steps 1 and 2: checked outputs and two-qubit gates removed}\label{sec:gates}
Step~1 is the condition for every later step. Every rewrite was checked against the original unitary, and every program sent passed the pipeline's own check on every measured input (Sec.~\ref{sec:pipeline}).

Figure~\ref{fig:design}(a) sketches one run, and panels (b) to (e) give two-qubit gates on C4, C2, C3 and C1, one row per method, on a log scale. Squares are the original circuit, unoptimized and after Qiskit Level 3 (fewest of 20 seeds), TKET's full peephole optimization~\cite{Sivarajah2020}, PyZX's full reduction~\cite{Kissinger2020} and PyZX followed by TKET. Diamonds are the AI rewrite, as given and after Qiskit Level 3. These are logical counts before routing, made without a device, and every output was checked against the original unitary. The circle is the pipeline's program as actually sent to IBM, after routing, with its range over the five runs. Routing always adds gates, so this comparison favors the conventional tools.

QuantufAi's pipeline reduced the two-qubit gate count of every circuit below that of Qiskit's Level 3 preset, given either the original or the pipeline's rewritten circuit. Against Qiskit Level 3 on the original circuit, the pipeline's program had 93--95\% fewer two-qubit gates on C3, 98.4\% fewer on C4, 74--75\% on C2, 48--50\% on C1 and 74--78\% on \RSC\ (Table~\ref{tab:bench}). The two stages did different work. On C3 and C4 the rewrite did most of it, 569 and 546 gates down to 105 and 30 after Qiskit Level 3. On \RSC\ the rewrite saved almost nothing, 147 to 142, and the gate-reduction search took the count to 33--38. On paper the rewrite alone was matched or beaten on all four circuits. On C3 and C4 PyZX followed by TKET reached 68 and 20, against 68 and 22 for the rewrite after Qiskit Level 3, so the large reductions the rewrite made there are within reach of ZX-calculus methods.  On C1 the rewrite's 50 was below the 56 of the four tools in Fig.~\ref{fig:design}(e), but among the wider settings TKET reached 39 and GUOQ 43 (supplementary Table~S17). Published outputs for the same adder reach 50 with the optimizer of Nam \emph{et al.}~\cite{Nam2018} and 36 with the commercial tool QMill~\cite{QMill2025}. We counted both files and checked each again against the original unitary. On C2 the rewrite's 44 was below the 52 of the four tools in Fig.~\ref{fig:design}(c) and was matched by GUOQ at 44. The pipeline's programs as sent, after routing, had fewer two-qubit gates than any open-source tool gave before routing on three circuits, 19--20 against 44 on C2, 28--41 against 58 on C3 and 9 against 10 on C4. On C1 they did not, since TKET's 39 and GUOQ's 43 are below the 47--49 sent. QMill's 36 on C1 is also lower than the pipeline's program as sent. On C3 and C4 it was the second stage that made the difference, taking those 105 and 30 gates to 28--41 and 9 on the same qubits. Every value is in supplementary Table~S12, and every circuit as sent in supplementary Fig.~S4.

\subsection{Step 3: success rates on hardware}\label{sec:success}
Figure~\ref{fig:success}(a) gives two-qubit gates as sent on C4, C2 and \RSC\ for Qiskit Level 3 on the original circuit, Qiskit Level 3 on the AI rewrite and the pipeline's pre-selected program. Panels (b) to (d) give percent right for the same three programs. Each group of bars is one IBM run whose programs ran in the same jobs, 12{,}288 shots each. Across groups the machine, calibration and placement differ, which is why heights move from run to run. The dashed line is a blind guess. The two shaded groups on the right are Rigetti and IQM. They are never pooled with the IBM results. Each compares programs with one another on one machine, not one provider with another.

Median percent right rose from Qiskit Level 3 to the pipeline's program on every circuit. C3 went from 16.6\% to 77.7\%, C4 from 19.6\% to 87.0\%, C2 from 62.7\% to 76.0\%, C1 from 41.8\% to 71.7\% and \RSC\ from 53.7\% to 81.1\%. On \textit{ibm\_kingston}'s first run, C4, compiled to 9 two-qubit gates where the benchmark used 546, read 87.03\% against 15.98\%, the latter little above a blind guess of 12.50\%. The three circuits in the figure span the study. C4 has the largest mean gain over Qiskit Level 3, +65.4 points, and owes it almost entirely to the rewrite. C2 has the smallest, +16.0, and owes it to the compile steps. \RSC\ was selected outside pipeline development.

Under the per-run test fixed before the runs (supplementary Table~S13), the pipeline read higher than Qiskit Level 3 on the original circuit in all 25 cases, by +5.0 to +71.0 points. On the first run of each of the four processors, QuantufAi's program returned the correct answer in a larger share of shots than the baseline and than the benchmark on all five circuits, 20 of 20 cases each, and 15 of 15 each without \textit{ibm\_kingston}. Against Qiskit Level 3 given the AI rewrite it read higher in 23 of 25. The two others were both on \textit{ibm\_kingston} and were ``no difference shown''. They are C4 on the first run, +1.37 points and positive in 10 of 12 repeats, where the rewrite alone already reached 85.7\%, and C1 on the second, $-1.26$ points and positive in 9 of 12. Without \textit{ibm\_kingston} both counts are 15 of 15. The pipeline's program read highest of all seven in 24 of 25 cases. The exception was C1 on \textit{ibm\_kingston}'s second run, 74.1\% against 75.3\% for Qiskit Level 3 on the rewrite. More seed search does not reproduce the gain. With 1{,}000 seeds instead of 20, Qiskit compiled exactly program~3's program on C3, C4 and C2 in every run. On C1 it found 8--10 fewer gates yet read $-12.1$ to +7.4 points from program~3 (supplementary Table~S2). On the held-out \RSC\ the pipeline read higher than Qiskit Level 3 in all five runs, by +14.4 to +37.5 points, and higher than Qiskit Level 3 on the rewrite in all five, by +13.2 to +26.6.

On Rigetti's \textit{Cepheus-1-108Q}, each session ran under its own plan filed before any task, with 6 repeats of 1{,}024 shots per program. Resources were unequal. Our program had placement test runs and avoided qubits our chip check found dead, while most Qiskit programs had one seed and no error data (supplementary Sec.~S3). Without gate reduction the held-out circuit is long for current devices. On IBM, Qiskit Level 3 sent 142 to 147 two-qubit gates for it. On this machine every program without the gate-reduction steps read near a blind guess of 3.13\%, the four Qiskit programs 1.35 to 2.33\% and the two compiles by Rigetti's own tools, with 116 and 131 two-qubit gates, 3.11 and 3.60\%. QuantufAi's program, with 33 two-qubit gates, read 26.45\%. We read this as consistent with the gate-count effect seen on IBM, not as a ranking of compilers or machines. The C4 and C2 sessions were run after \RSC's reading was seen, because those circuits were known to read well on this machine. On C2 ours read 53.2\% against at most 15.8\% for Qiskit. On C4 it read 60.2\% on qubits chosen by short test runs of this circuit and 36.0\% on the set ranked first by the published calibration data, against 45.9\% for Qiskit Level 3 on the rewrite. A general ranking is not tuned to one circuit, so a test of that circuit can find a better fit. Earlier sessions without the gate-reduction steps read the same as Qiskit's best program on C4 and 0.3--3.9 points above it on C2.

On IQM's 54-qubit \textit{Emerald}, the sessions had 6 repeats of 1{,}024 shots per program and 5 where a task failed. The circuits were chosen with the IBM and Rigetti readings known, the first session stopped early, three tasks failed, and resources were again unequal. On C4 our program read 86.0\% against 76.3\% for Qiskit Level 3 on the rewrite, and the pipeline's task ran after Qiskit's in every repeat. On C2 ours read 81.0\% against 64.5\%. \RSC\ read 79.7\% against 51.6\%, but it ran on a third attempt after C4 and C2 were read, so it is excluded from the conclusions. Qiskit Level 3 on the original circuit read lower than both on all three circuits, 13.5\%, 52.2\% and 35.7\% (supplementary Table~S16).

\subsection{Step 3: runs that did not favor the pipeline}\label{sec:unfav}\label{sec:fresh}

Four additional runs used the same design as the primary runs, with all seven programs of each of the five circuits in the same jobs and 12 repeats of 1,024 shots. Three were early second runs, on \textit{ibm\_fez}, \textit{ibm\_marrakesh} and \textit{ibm\_pittsburgh}, made before IBM had recalibrated, which the plan reports beside the primary runs. The fourth was an extra \textit{ibm\_pittsburgh} run made after a recalibration and outside the plan. All four are reported in full, for 45 run–circuit cases in all.

Two of the four additional runs had a case that did not favor the pipeline. Both involved C1, the circuit where the pipeline removed the fewest gates.  On the early second \textit{ibm\_pittsburgh} run the pipeline read 2.00 points below Qiskit Level 3 on the rewrite, ``no difference shown''. On the extra \textit{ibm\_pittsburgh} run it read lower than every Qiskit program on C1, by 6.46 points against Qiskit Level 3 and 17.47 against Qiskit Level 3 on the rewrite, below zero in all 12 repeats. That run's whole-chip check listed 82 couplers as unusable, and on its other four circuits the pipeline still read higher than every Qiskit program. Across all nine runs the pipeline read higher than Qiskit Level 3 in 44 of 45 cases.

In six of the nine runs IBM published new calibration values between a run's preparation and its jobs (supplementary Table~S1). The fewest-gates rule picked the best-reading candidate in 42 of 45 cases. The three exceptions were all on C1 and all in runs with a republication. They are \textit{ibm\_kingston}'s second run, where the pick read 3.4 points below candidate~7, and \textit{ibm\_pittsburgh}'s early second run and extra run, 6.5 and 30.3 points below candidate~6. In the three runs without a republication the pick was always the best candidate.  What the cases show is that the fewest two-qubit gates, a proxy fixed hours before the jobs, did not always mark the best program. Supplementary Sec.~S4 gives the repeat-level detail.

\begin{figure}[t]
\includegraphics[width=\columnwidth]{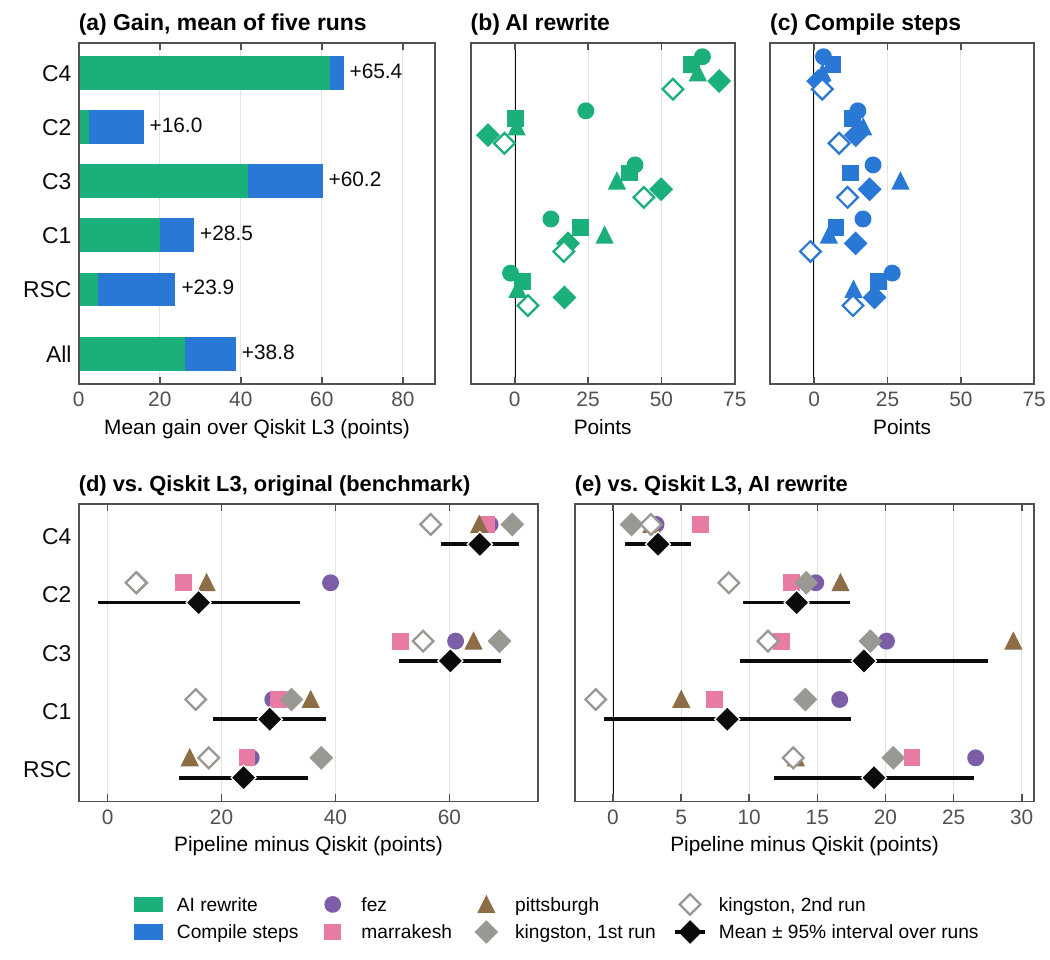}
\caption{\label{fig:gaps}\textbf{Step 4: size, consistency and source of the gain, five runs.} (a) Mean gain of the pipeline's pre-selected program over Qiskit Level 3 on the original circuit, split into the AI rewrite (green; program 3 minus program 2) and the compile steps (blue; the pick minus program 3, on the same qubits when candidate 5 or 7 is picked); the number is their sum. (b), (c) The two parts for each run. (d), (e) The pick minus Qiskit Level 3 on the original circuit (d) and on the AI rewrite (e): each run's mean over its 12 repeats, colored by processor (open diamond, \textit{ibm\_kingston}'s second run), and the mean over runs with its 95\% $t$ interval (black; runs as the unit). Panels (c) and (e) plot the same differences. Computed from raw shots, the two parts add to each run's gap; programs 2 and 3 are placed separately, so the rewrite's part may include placement. The bars in (a) and the per-run points in (b)--(e) are drawn without error bars. The spread between runs is the black interval in (d) and (e), and the interval within each run is in Figs.~S1 and S3. Per-run verdicts: Table~S13; values: Table~S14.}
\end{figure}

\subsection{Step 4: where the gain comes from}\label{sec:split}
Because the programs of a repeat ran in the same job, Fig.~\ref{fig:gaps} takes differences within each repeat, and a gap is the mean of the 12 differences in percentage points. The gain over Qiskit Level 3 is split in two. The rewrite part is program~3 minus program~2, which differ only in the circuit Qiskit is given. The compile part is the pick minus program~3, which share the same qubits unless candidate~6 is picked, as on C1 in four of the five runs. Program~3 cancels, so the two parts add exactly to the total. Panel (a) stacks the two parts as means over the five runs, with the sum at the end of each bar. Panels (b) and (c) give each run's two parts. Panels (d) and (e) give each run's gap to program~2 and to program~3, with the mean over runs and its 95\% $t$ interval. Only IBM is in this figure.

The mean gain over Qiskit Level 3 was +65.4 points on C4, +60.2 on C3, +28.5 on C1, +23.9 on \RSC\ and +16.0 on C2. Over all 25 cases it was +38.8 points, 95\% CI +31.8 to +45.8 with runs as the unit, of which +26.2 came from the rewrite and +12.6 from the compile steps. Against program~3 the mean was +12.6, from +8.2 to +16.9. How the gain divides between the rewrite and QuantufAi's compile steps depends on the circuit. On C4, Qiskit Level 3 given QuantufAi's rewritten circuit already read 60.21 to 69.68 points above the benchmark on the four first runs, against 65.24 to 71.04 for QuantufAi's pipeline. Most of the gain comes with the rewrite. On \RSC\ the opposite holds. The rewrite moved Qiskit by $-1.4$ to +2.5 points on the three processors first run on days 0 and 1, and +16.9 on \textit{ibm\_kingston}, while the compile steps added +13.4 to +26.6. On C2 the rewrite alone ranged from $-9.1$ to +24.3 points and the compile steps added +13.1 to +16.7 in every first run. C3 and C1 gain from both. The compile part was positive on average on every circuit, from +3.3 on C4 to +19.2 on \RSC. C2's interval in (d) crosses zero, +16.0 from $-1.4$ to +33.4, because Qiskit's own placement varied most there (Sec.~\ref{sec:place}). The compile part compares programs on the same qubits, with that exception. The rewrite part compares programs Qiskit placed separately, so part of it may come from placement. QuantufAi's candidates kept Qiskit's qubits in the IBM runs, so these runs test the rewrite and the gate reduction, not a placement of QuantufAi's own. A linear mixed model with crossed random effects for run and circuit~\cite{GelmanHill2007,Bates2015}, supplementary Eq.~(S1), puts the variation between runs at $\sigma_{\rm run}=4.4$ points and between circuits at $\sigma_{\rm circ}=22.1$, with a residual of 7.9. With circuit-to-circuit variation included, the mean is still +38.8 points against Qiskit Level 3, 95\% CI +10.4 to +67.1, and +12.6 against Qiskit Level 3 on the rewrite, +3.5 to +21.6. The plan does not make statements across machines, so these summaries are only across runs.

\begin{figure}[t]
\includegraphics[width=\columnwidth]{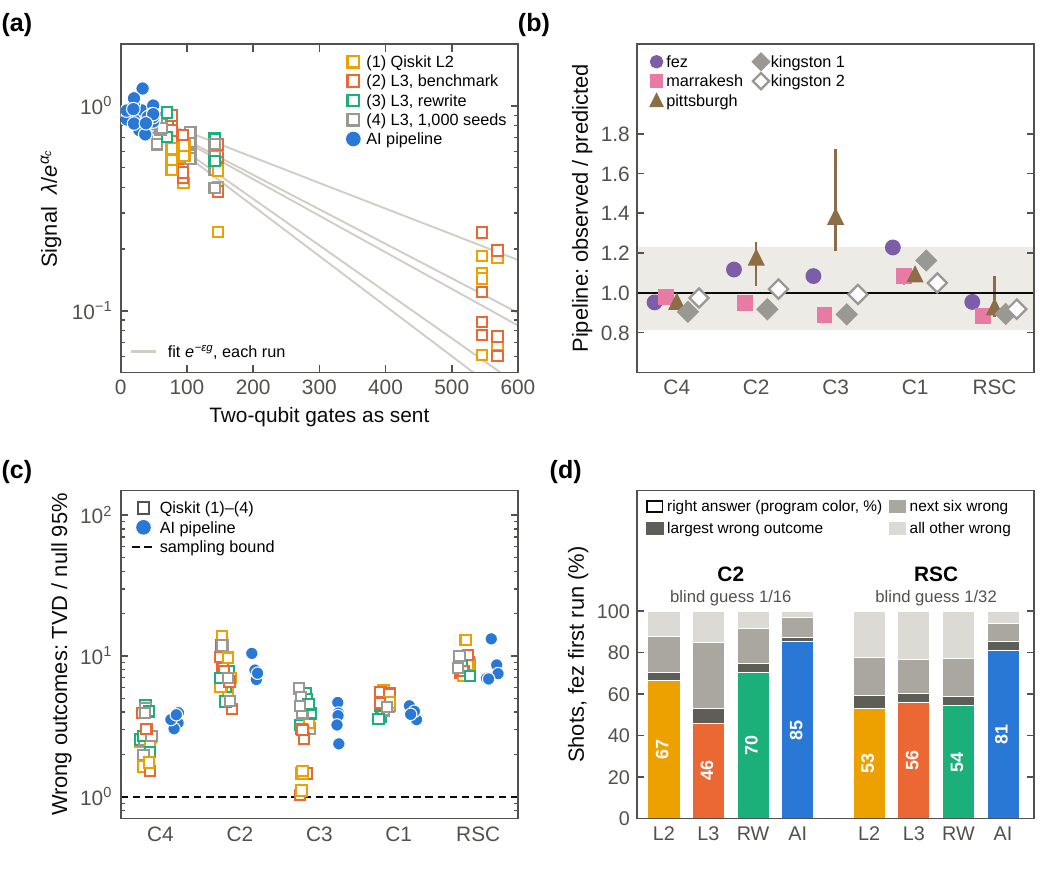}
\caption{\label{fig:noise}\textbf{Step 5: why the pipeline gains. Gates removed explain the gain to first order, five runs.} (a) Signal weight normalized by each circuit's fitted intercept, $\lambda e^{-\alpha_c}$, against two-qubit gates as sent. Open squares: Qiskit's programs (1)--(4), the only points fitted; filled circles: the pipeline's program, placed by its gate count alone; gray lines: the fit $e^{-\varepsilon g}$ for each run. (b) The pipeline's observed $\lambda$ over the prediction from the Qiskit-only fit, per run and circuit (color and shape give the processor), with 95\% bootstrap intervals over repeats, most of them smaller than the marker; the band is $\pm$ the median residual scatter of Qiskit's own programs about the same fits. (c) Total-variation distance (TVD) of each program's wrong-outcome distribution from uniform, over the 95th percentile expected from sampling alone; above the dashed line, uniform wrong outcomes are rejected. (d) Where each program's shots go for C2 and \RSC\ on \textit{ibm\_fez}'s first run, one bar per program summing to 100\%: the right answer (program color, percent printed), the most frequent wrong outcome (dark gray), the next six (mid gray) and all others (light gray). Each bar condenses one panel of supplementary Fig.~S6. Panels (a), (c) and (d) are drawn without error bars. L2, L3: Qiskit Levels 2 and 3 on the original; RW: Qiskit Level 3 on the AI rewrite; AI: the pipeline's pick.}
\end{figure}

\subsection{Step 5: why the pipeline gains}\label{sec:noise}\label{sec:dist}
To ask why the pipeline gains, Fig.~\ref{fig:noise} uses the signal weight $\lambda$ of Eq.~(\ref{eq:lambda}), which removes the share a blind guess would get right. For each run, Eq.~(\ref{eq:fit}) is fitted to Qiskit's programs 1 to 4 only, with one intercept per circuit and one slope $\varepsilon$ per run. The pipeline is never in the fit. Panel (a) plots each program's normalized signal against its two-qubit gates as sent, with the pipeline's programs placed by gate count alone. Panel (b) gives the pipeline's observed signal over the value the Qiskit-only fit predicts from its gate count. The gray band is the scatter of Qiskit's own programs about the same fits. Panel (c) asks whether wrong outcomes are uniform, as global depolarization predicts. Above the dashed line they are not. Panel (d) shows where every program's shots go for C2 and \RSC\ on \textit{ibm\_fez}'s first run. Only IBM is fitted.

The fits give $\varepsilon_{\rm eff}=0.29$--$0.56\%$ per two-qubit gate across the five runs, an effective rate that also carries single-qubit, idle and readout error. It is close to the median CZ error of 0.3\% that a recent benchmark used for Heron processors including \textit{ibm\_fez} and \textit{ibm\_marrakesh}~\cite{Sharma2026}, which points to a device rate. Applied to the pipeline's gate counts, fits made on Qiskit's programs alone predict its signal closely. Observed over predicted has a median of 0.97 and a range of 0.89--1.38 over the 25 cases, the size of the scatter of Qiskit's own programs about the same fits (rms 0.13--0.30 in $\ln\lambda$ by run). The prediction is not trivial. On \RSC, Qiskit's programs span only 142--147 gates, yet the fit extrapolates to the pipeline's 33--38 within 12\%. So the gains are what removing those gates should buy on these devices, to first order, and there is no sign of a route other than gate count.

\begin{figure}[t]
\includegraphics[width=\columnwidth]{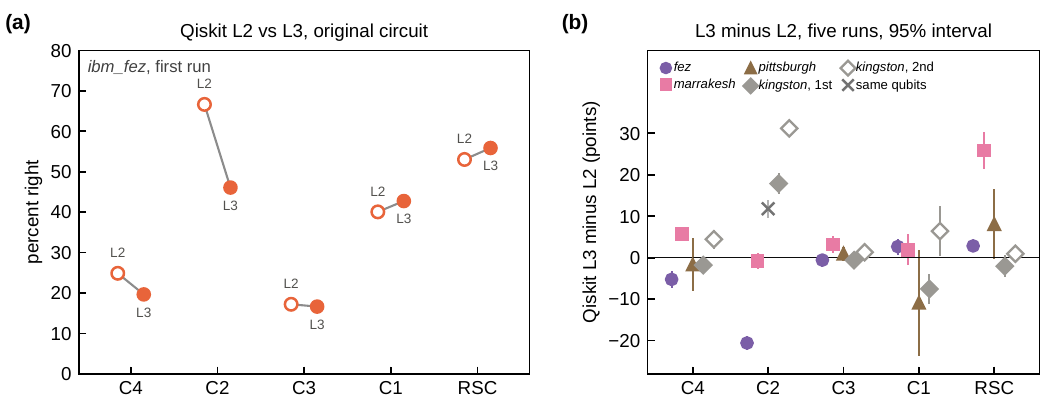}
\caption{\label{fig:place}\textbf{What the model misses: qubit placement at the same gate count.} (a) \textit{ibm\_fez}'s first run: percent right of Qiskit Level~2 (open) and Level~3 (filled) on the original circuit, which send nearly the same two-qubit gate count (C1: 95 against 94) on qubits each preset chose.  Each point is 12{,}288 shots, so its binomial $1\sigma$ is at most 0.45 points, smaller than the marker. (b) Level~3 minus Level~2 in the five runs, mean of 12 per-repeat differences with 95\% $t$ interval, in places smaller than the marker; both programs ran in the same jobs; color and shape give the processor. Cross: C2 on \textit{ibm\_pittsburgh}'s first run, where both presets used the same qubits. All nine runs: supplementary Fig.~S7.}
\end{figure}

Two features do not fit global depolarization. First, Qiskit's residuals are 12--16 times larger than shot noise. Programs with the same gate count differ by far more than sampling allows, which is placement (Sec.~\ref{sec:place}). Second, wrong outcomes are not uniform. In all 175 programs of the runs the total-variation distance (TVD) of the wrong outcomes from uniform exceeded its 95\% sampling bound, by a median factor of 4.7 for Qiskit's programs and 4.1 for the pipeline's picks (Fig.~\ref{fig:noise}c). They also sit close to the right answer. The Hamming distance of a program's wrong outcomes from the right answer was below the uniform expectation in 169 of 175  programs. On C1 its median was 2.4 bit flips against 5.0 for uniform noise, and on \RSC\ 2.3 against 2.6 (supplementary Table~S10). Relaxation, asymmetric readout and correlated two-qubit errors concentrate errors on particular outcomes~\cite{Fefferman2024,Krantz2019,Bravyi2021}, and structured circuits carry no guarantee of scrambling~\cite{Proctor2022}. The signal weight uses only $P(r)$, so this structure does not bias $\varepsilon_{\rm eff}$. In panel (d) the right answer is the most frequent outcome in all 35 programs of that run, and the pipeline puts the most weight on it, 85.2\% on C2 and 81.1\% on \RSC\ against 46.1\% and 55.9\% for Qiskit Level 3. On C2, Qiskit Level 2 read 66.6\% on the same run, 20.6 points above Level 3 at the same gate count, a placement effect (Fig.~\ref{fig:place}).

\subsection{What the model misses: qubit placement}\label{sec:place}
Figure~\ref{fig:place} measures placement with the gate count held fixed. Qiskit's Level-2 and Level-3 presets send nearly the same two-qubit gate count on the original circuit (C1: 95--96 against 94) but choose their qubits and routes separately, so their difference in the same jobs is placement and routing. On \textit{ibm\_fez}'s first run (Fig.~\ref{fig:place}a) Level~3 read \real{20.6} points below Level~2 on C2 and \real{5.2} below on C4, and within \real{3} points on C3, C1 and \RSC. Over the five runs (Fig.~\ref{fig:place}b) the two presets differed by more than 5 points in \real{10 of 24} cases on different qubits, from \real{$-20.6$} to \real{+31.2} points (C2, \textit{ibm\_kingston}'s second run), with no consistent sign by circuit or processor. On C2 of \textit{ibm\_pittsburgh}'s first run both presets used the same qubits and still differed by \real{11.8} points, so routing on the same qubits can also matter. This scatter is the overdispersion of Sec.~\ref{sec:noise} and the source of C2's wide interval in Fig.~\ref{fig:gaps}. When Qiskit's Level-3 compile lands on good qubits, there is less for the pipeline to gain. Supplementary Fig.~S7 gives the same comparison for all nine runs.

The pipeline's candidates keep program~3's qubits, so on C4, C2 and C3 they offer no placement comparison of their own. On \RSC, candidates 5 and 6 sat on different qubits: on \textit{ibm\_fez}'s first run, at 67 and 65 two-qubit gates, they differed by \real{0.6} points; on \textit{ibm\_kingston}'s first run, ordered with every result open, they differed by \real{11.4} points at 67 gates each (Fig.~S7). The fewest-gates rule counts gates and not qubits, which is how it can miss the best candidate, as on C1 (Sec.~\ref{sec:unfav}). A pilot on two fixed qubit sets and the added runs placed on our own whole-chip measurement are reported in supplementary Secs.~S4, S6 and S10. 

For the other vendors, we also compared placements of the same program. On C4 on Rigetti, runs of the circuit found qubits on which the same program of QuantufAi's pipeline read 60.2\%, against 36.0\% on the set ranked first by the published calibration data. On IQM \textit{Emerald} the same comparison was 86.0\% against 85.7\% on C4 and 81.0\% against 78.2\% on C2, so for these circuits placement mattered less in that session.

\subsection{Comparison with prior work}\label{sec:lit}
Table~\ref{tab:lit} sets the measured effects beside published ones. Four comparisons stand out. 

First, on success rate, the pipeline's program returned the right answer 2.26 times as often as Qiskit Level 3, as a geometric mean over the 25  cases, with a median of 1.85 and a range of 1.07--6.22.  Noise-adaptive mapping reported an average 2.9$\times$, up to 18$\times$, over the Qiskit of 2019~\cite{Murali2019}, and variability-aware allocation up to 1.7$\times$ in simulation and 1.9$\times$ on a five-qubit device~\cite{Tannu2019}. Our baseline already selects qubits using calibration data and was given 20 seeds. A gain of the same order on top of it came with fewer gates, and part of the rewrite's share may come from placement (Sec.~\ref{sec:split}). Second, beside AI-driven optimizers, a learning-based optimizer reported gate counts and a fidelity modeled from calibration data, not measured~\cite{Li2024Quarl}. Recent agentic and language-model systems report up to 73\% lower compiled cost~\cite{Crichigno2026} and lower Toffoli and qubit counts in seven of eight tasks~\cite{Gu2026}, with verification built into the search~\cite{Khattar2026}. A ZX-calculus optimizer found by language-model agents reports about 28\% fewer two-qubit gates on circuits of up to 8{,}192 qubits, with the unitary preserved by construction rather than checked~\cite{Zhang2026LuWu}. This study measures, on four IBM Heron processors and in the same jobs as Qiskit's presets, how often the pipeline's checked programs return the right answer. These comparisons concern hardware outcomes only. We do not compare methods, which for the platform evaluated here are not disclosed. Third, calibration-aware remapping~\cite{NationTreinish2023} is the user-side tool closest to our added runs (supplementary Secs.~S4 and S10), and both rest on how well calibration describes the device at run time (Secs.~\ref{sec:fresh} and \ref{sec:place}). Nation and Treinish's work established that calibration-aware placement can recover performance otherwise lost to spatial variations in hardware quality. Fourth, our effective per-gate error, 0.29--0.56\%, sits at or below the error per layered gate reported for the 133-qubit Heron r1 \textit{ibm\_montecarlo}, $6.2\times10^{-3}$, and well below the Eagle \textit{ibm\_sherbrooke}~\cite{McKay2023}, $1.7\times10^{-2}$. That is the expected range for Heron r2 and r3, which is consistent with reading $\varepsilon_{\rm eff}$ as a physical device rate rather than a fitting artifact. A recent benchmark of optimization algorithms on Heron processors, including \textit{ibm\_fez} and \textit{ibm\_marrakesh}, predicted fidelity as $(1-\varepsilon)^{N}$ from a median CZ error of $3\times10^{-3}$ without testing that model on measured success~\cite{Sharma2026}. Our fit tests it. Our rate, 0.29--0.56\%, is close to that value, and its upper part lies above it, as expected for a rate that also carries single-qubit and readout error. Our analysis also goes further in three ways. The rate is fitted to Qiskit's programs in the same jobs rather than taken from calibration data, the fit predicts the pipeline's signal without ever seeing it (Sec.~\ref{sec:noise}), and the wrong-outcome distributions and the placement scatter show where a single per-gate rate stops describing the device (Secs.~\ref{sec:noise} and \ref{sec:place}).

\begin{table}[t]
\caption{\label{tab:lit}Measured effects beside prior work. Ratios are success with the method over success with the baseline. EPLG: error per layered gate.}
\begin{ruledtabular}\footnotesize\setlength{\tabcolsep}{2.5pt}
\begin{tabular}{p{\dimexpr0.26\columnwidth\relax}p{\dimexpr0.30\columnwidth\relax}p{\dimexpr0.36\columnwidth\relax}}
Work & Lever, baseline & Reported effect\\
\hline
Murali \emph{et al.}~\cite{Murali2019} & Noise-adaptive mapping vs Qiskit (2019), IBM & 2.9$\times$ mean, up to 18$\times$\\
Tannu, Qureshi~\cite{Tannu2019} & Variability-aware allocation, IBM & up to 1.7$\times$ (sim.), 1.9$\times$ (IBM-Q5)\\
Nam \emph{et al.}~\cite{Nam2018} & Gate-count optimization & $>$36\% fewer gates (large QFT), counts only\\
Li \emph{et al.}~\cite{Li2024Quarl} & Reinforcement-learning optimizer, Nam \emph{et al.} set & 36.6\% fewer gates (IBM set), fidelity modeled, no hardware\\
McKay \emph{et al.}~\cite{McKay2023} & Layer fidelity & EPLG $6.2\times10^{-3}$ (Heron r1), $1.7\times10^{-2}$ (Eagle)\\
Nation, Treinish~\cite{NationTreinish2023} & Calibration-aware remapping of compiled circuits & Placement scored by calibration data\\
Crichigno, Flammia~\cite{Crichigno2026} & AI agents, frozen verifiers & up to 73\% lower compiled cost\\
Gu \emph{et al.}~\cite{Gu2026} & LLM-driven evolutionary search & fewer Toffolis and qubits in 7 of 8 tasks\\
Khattar \emph{et al.}~\cite{Khattar2026} & Agentic compilation, verifiable structure & compiled cost, classically checked\\
Zhang \emph{et al.}~\cite{Zhang2026LuWu} & LLM-evolved ZX-calculus optimizer vs Qiskit L3 and six optimizers & about 28\% fewer 2q gates and 57\% fewer T gates, 131 circuits up to 8{,}192 qubits, counts only, no hardware\\
\hline
This work & AI optimization (QuantufAi) vs Qiskit L3 (2026), 4 Heron r2/r3 & \real{2.26$\times$} geo.\ mean (\real{1.07--6.22$\times$}); \real{+38.8} points [\real{10.4, 67.1}]; 48--98\% fewer 2q gates; $\varepsilon_{\rm eff}$ \real{0.29--0.56\%}\\
This work & Same, vs Qiskit L3 on the AI rewrite & \real{1.20$\times$} geo.\ mean; \real{+12.6} points [\real{3.5, 21.6}]\\
\end{tabular}
\end{ruledtabular}
\end{table}

\section{Discussion}

Applied to QuantufAi's pipeline, the protocol gave a result at each step. On all four IBM Heron processors the pipeline's program read higher than Qiskit Level~3 in every case, and in 44 of 45 cases across all nine runs. It read higher than Qiskit given the same AI rewrite in 23 of 25  cases, so the second stage adds to what the rewrite gives. The gain held on the held-out circuit, by 14 to 38 points. In the runs every program sat on qubits Qiskit chose, so the pipeline did not gain by picking an easier set of qubits. The gain came on processors already in service, with no change to the hardware.

A per-gate error model fitted only to Qiskit's programs predicts the pipeline's signal within the scatter of Qiskit's own programs. To first order, the gains are what the removed gates should buy. By the same model, any front end that sends a program with the same two-qubit gate count on the same qubits should read the same, to first order. The hardware measures gates removed, not the method that removed them. Every rewrite was checked against the original unitary, and every program sent passed the pipeline's own check on every measured input, so within the tolerance of those checks the gain does not come from approximating the computation.

The steps also showed what a gate count or a single success rate would not. In step~2, open-source or published optimizers matched or beat the AI rewrite alone on all four circuits where they were compared, so the hardware gain is a gain over Qiskit, not over the best rewriting available. In step~3, with every run reported, the fewest-gates rule missed the pipeline's best candidate in three of 45 cases, all on C1. In step~4, how the gain divides between the rewrite and QuantufAi's compile steps depends on the circuit.

What the model misses is placement. At the same gate count, Qiskit's two presets differed by up to 31 points, with no consistent sign. Gate reduction lowers a program's exposure to noise, and placement sets how much noise each gate carries. The runs do not show whether the AI gain depends on the qubits, because the pipeline kept Qiskit's qubits; a crossed run fixed in advance, with the same programs on two qubit sets, could test it.

Placement by Qiskit and by calibration-aware methods~\cite{NationTreinish2023} uses the provider's calibration data. When those data change between compilation and execution, a comparison of compilers can be confounded, so we recorded such changes for every run as a possible confounder. On C1 the gate-count pick read below Qiskit Level~3 on the rewrite in two repeat runs on \textit{ibm\_pittsburgh} and in \textit{ibm\_kingston}'s second run. These were the three cases where the pick missed the pipeline's best candidate, and each came in a run with a change after compilation. With nine runs no cause is claimed. The cases show only that the fewest two-qubit gates, a proxy fixed hours before the jobs, did not always mark the program that read highest.

The study therefore adopted a second rule, which selects each side's program by measurement. Each side's program, QuantufAi's among its three candidates and Qiskit's among its four programs, is the one with the highest percent right on one half of the 12 repeats and is judged on the other half, and the halves then swap. This needs every candidate run on the processor and a known right answer. Written down before the extra \textit{ibm\_pittsburgh} run, this rule read QuantufAi's program above Qiskit's measured choice on all five circuits of that run, by 4.86 to 13.44 points.
The design of this study can be reused to judge any new AI-based circuit optimizer. It asks only for the optimizer's outputs, so it applies whether or not the method is disclosed. For the same reason, step~1 checks every output even when an optimizer is built to preserve the unitary by construction~\cite{Zhang2026LuWu}.

\emph{Limitations.} The study has the following limitations.(i) One team, with the study agents (Sec.~\ref{sec:agents}), prepared, sent and analyzed every program. Blind recounts confirmed the counts but not the verdicts, and no third party compiled the programs. (ii) The pipeline used far more computing time than Qiskit's 20-seed compiles, a hidden cost that can inflate gains~\cite{Kundu2026}, and there was no equal-time Qiskit control.  (iii) The \textit{ibm\_kingston} runs were ordered with other results known, and every count is also given without them. (iv) Four circuits were used in development, so the pipeline's counts and success rates on them are in-sample. That the fifth was not rests on QuantufAi's statement. (v) On C3 the answer-bit order is unproven on five of the nine runs, two of them counted (supplementary Sec.~S2). (vi) The noise and placement analyses are not tests. The placement comparison is between Qiskit's own presets; the pilot, with one job per cell, and the added placement runs, without raw counts, are in the supplement only. (vii) Qiskit is the only compiler run on the IBM processors. On paper the AI rewrite alone is matched or beaten on all four circuits, by open-source tools on each and by published outputs on C1 (Sec.~\ref{sec:gates}). So the hardware gain is a gain over Qiskit, not over the best rewriting available. Commercial tools such as QMill~\cite{QMill2025} were not run, and of QMill we only counted published files. The optimizer of Ref.~\onlinecite{Zhang2026LuWu} appeared after the runs of this study and is not among the tools counted or run. (viii) The Rigetti and IQM sessions carry no test and had unequal resources. All three vendors' processors are superconducting. (ix) The platform's method is not disclosed. Its programs as sent can be checked and run. (x) The circuits are small, at most 10 qubits and 569 two-qubit gates as sent, below the roughly 770 two-qubit gates where a Heron benchmark finds its problems noise-dominated~\cite{Sharma2026}.  At this size step~1 could compare whole unitaries, a check whose cost grows exponentially with the number of qubits, so larger circuits need equivalence checkers~\cite{Burgholzer2021,Hietala2021}.

\section{Conclusion}

We set out a five-step protocol for judging AI circuit optimizers on hardware and applied it to one pipeline. The pipeline that rewrites the circuit, reduces its two-qubit gates, and picks among checked candidates returned the correct answer in a larger share of shots than Qiskit's Level 2 and Level 3 presets on all five circuits, including the held-out circuit, with 47.9\% to 98.4\% fewer two-qubit gates than the benchmark. It did so on the first run of each of four 156-qubit IBM processors, and again on \textit{ibm\_kingston}'s second run, ordered with the first run's result open and on a new calibration. A per-gate error model fitted to Qiskit's programs alone accounts for the gain to first order, and qubit placement, which the model misses, is the second lever. In this way, the study answers the call for ablations, consistent comparison protocols, and runs on real hardware~\cite{Kundu2026}, and it measures how far gate counts carry to success on a processor. Its five-step design can serve as a common protocol for judging new AI-based optimizers, from checked gate counts against open-source and published tools to success measured on hardware against the provider's preset in the same jobs. Next steps are a second, openly documented optimizer taken through the same five steps, equal-resource runs, measurement-based selection and placement on chip measurements taken just before the jobs, under a plan fixed in advance, and larger circuits such as those of Ref.~\onlinecite{Liaqat2026}.

The same questions will arise for fault-tolerant circuits. There the cost of a circuit is set less by its two-qubit gates than by quantities such as its T count, and learned optimizers that target those quantities are appearing. One, found by language-model agents, reports about 57\% fewer T gates on 131 circuits of up to 8{,}192 qubits~\cite{Zhang2026LuWu}, and another, trained end to end with a learned circuit extractor, lets its objective weight T gates, two-qubit gates or total gates~\cite{chen2026zxrl}. Both report gate counts. The verify and quantify steps apply to such outputs as they stand. How the execute, separate and test steps carry over to error-corrected circuits is an open question.

\begin{acknowledgments}
QuantufAi, Inc. provided all quantum hardware access, all runs of its optimization software, and all other experimental resources for this study. T.A.S. took part in this collaboration without external or institutional funding and without the use of University of Illinois Chicago resources. The affiliation of T.A.S. is listed for identification only and does not represent an institutional endorsement.  R.T.G. took part in this collaboration without external or institutional funding and without the use of Tulane University resources. The affiliation of R.T.G. is listed for identification only and does not represent an institutional endorsement. We acknowledge the use of IBM Quantum services for this work. The views expressed are those of the authors, and do not reflect the official policy or position of IBM or the IBM Quantum team. We also acknowledge the use of Rigetti Computing's \textit{Cepheus-1-108Q} and IQM's \textit{Emerald} processors, accessed through Amazon Braket. The views expressed are likewise those of the authors and do not reflect the official policy or position of Rigetti Computing, IQM Quantum Computers or Amazon Web Services. The use of AI tools in this study is described in Sec.~\ref{sec:agents}.  Anthropic's Claude Fable 5.2 (extra setting) was utilized for generating text and code; in particular, for literature discovery, Python code for plotting data and copyediting during manuscript preparation. All cited sources and
generated text were independently verified by the authors.  
\end{acknowledgments}

\section*{Author Declarations}
\subsection*{Conflict of Interest}
R.T.G. and T.D. hold equity in QuantufAi, Inc. T.D. is the company's founder and R.T.G. is affiliated with it. The company developed the pipeline studied here and covered all hardware access. T.A.S. holds no equity in the company and is affiliated with a university alone.
\subsection*{Author Contributions}
All authors contributed to this work, to varying degrees. T.A.S. designed the study. T.D. enabled its execution and provided the technical work and support behind it. R.T.G. and T.A.S. directed the pipeline, the hardware runs and the analysis, which the study agents carried out on their instruction, and advised on strengthening the benchmarks against which the pipeline is compared.

\section*{Data Availability Statement}
The supplementary material for this article, including data and code, is available on Zenodo (DOI: 10.5281/zenodo.24793244)~\cite{VQuESTZenodo}.

\bibliographystyle{aipnum4-1}
\bibliography{references}

@article{Preskill2018,
  author = {J. Preskill},
  title = {{Quantum computing in the NISQ era and beyond}},
  year = {2018},
  journal = {Quantum},
  volume = {2},
  pages = {79},
  doi = {10.22331/q-2018-08-06-79},
  eprint = {1801.00862},
  archivePrefix = {arXiv}
}

@article{Quetschlich2023,
  author = {N. Quetschlich and L. Burgholzer and R. Wille},
  title = {{MQT Bench: Benchmarking software and design automation tools for quantum computing}},
  year = {2023},
  journal = {Quantum},
  volume = {7},
  pages = {1062},
  doi = {10.22331/q-2023-07-20-1062},
  eprint = {2204.13719},
  archivePrefix = {arXiv}
}

@article{Fuchs1999,
  author = {C. A. Fuchs and J. van de Graaf},
  title = {{Cryptographic distinguishability measures for quantum-mechanical states}},
  year = {1999},
  journal = {IEEE Transactions on Information Theory},
  volume = {45},
  number = {4},
  pages = {1216--1227},
  doi = {10.1109/18.761271},
  eprint = {quant-ph/9712042},
  archivePrefix = {arXiv}
}

@article{Amy2014,
  author = {M. Amy and D. Maslov and M. Mosca},
  title = {{Polynomial-time T-depth optimization of Clifford+T circuits via matroid partitioning}},
  year = {2014},
  journal = {IEEE Transactions on Computer-Aided Design of Integrated Circuits and Systems},
  volume = {33},
  number = {10},
  pages = {1476--1489},
  doi = {10.1109/TCAD.2014.2341953},
  eprint = {1303.2042},
  archivePrefix = {arXiv}
}

@article{Nam2018,
  author = {Y. Nam and N. J. Ross and Y. Su and A. M. Childs and D. Maslov},
  title = {{Automated optimization of large quantum circuits with continuous parameters}},
  year = {2018},
  journal = {npj Quantum Information},
  volume = {4},
  pages = {23},
  doi = {10.1038/s41534-018-0072-4},
  eprint = {1710.07345},
  archivePrefix = {arXiv}
}

@article{Kissinger2020,
  author = {A. Kissinger and J. van de Wetering},
  title = {{Reducing the number of non-Clifford gates in quantum circuits}},
  year = {2020},
  journal = {Physical Review A},
  volume = {102},
  pages = {022406},
  doi = {10.1103/PhysRevA.102.022406},
  eprint = {1903.10477},
  archivePrefix = {arXiv}
}

@article{Burgholzer2021,
  author = {L. Burgholzer and R. Wille},
  title = {{Advanced equivalence checking for quantum circuits}},
  year = {2021},
  journal = {IEEE Transactions on Computer-Aided Design of Integrated Circuits and Systems},
  volume = {40},
  number = {9},
  pages = {1810--1824},
  doi = {10.1109/TCAD.2020.3032630},
  eprint = {2004.08420},
  archivePrefix = {arXiv}
}

@article{Hietala2021,
  author = {K. Hietala and R. Rand and S.-H. Hung and X. Wu and M. Hicks},
  title = {{A verified optimizer for quantum circuits}},
  year = {2021},
  journal = {Proceedings of the ACM on Programming Languages},
  volume = {5},
  number = {POPL},
  pages = {37},
  doi = {10.1145/3434318},
  eprint = {1912.02250},
  archivePrefix = {arXiv}
}

@inproceedings{Murali2019,
  author = {P. Murali and J. M. Baker and A. Javadi-Abhari and F. T. Chong and M. Martonosi},
  title = {{Noise-adaptive compiler mappings for noisy intermediate-scale quantum computers}},
  year = {2019},
  booktitle = {Proc. ASPLOS},
  pages = {1015--1029},
  doi = {10.1145/3297858.3304075},
  eprint = {1901.11054},
  archivePrefix = {arXiv}
}

@inproceedings{Tannu2019,
  author = {S. S. Tannu and M. K. Qureshi},
  title = {{Not all qubits are created equal: A case for variability-aware policies for NISQ-era quantum computers}},
  year = {2019},
  booktitle = {Proc. ASPLOS},
  pages = {987--999},
  doi = {10.1145/3297858.3304007},
  eprint = {1805.10224},
  archivePrefix = {arXiv}
}

@article{Chamberland2020,
  author = {C. Chamberland and G. Zhu and T. J. Yoder and J. B. Hertzberg and A. W. Cross},
  title = {{Topological and subsystem codes on low-degree graphs with flag qubits}},
  year = {2020},
  journal = {Physical Review X},
  volume = {10},
  pages = {011022},
  doi = {10.1103/PhysRevX.10.011022},
  eprint = {1907.09528},
  archivePrefix = {arXiv}
}

@article{Krantz2019,
  author = {P. Krantz and M. Kjaergaard and F. Yan and T. P. Orlando and S. Gustavsson and W. D. Oliver},
  title = {{A quantum engineer's guide to superconducting qubits}},
  year = {2019},
  journal = {Applied Physics Reviews},
  volume = {6},
  pages = {021318},
  doi = {10.1063/1.5089550},
  eprint = {1904.06560},
  archivePrefix = {arXiv}
}

@misc{IBMPitt,
  author = {{IBM Quantum}},
  title = {{ibm\_pittsburgh (Heron r3)}},
  year = {2025},
  howpublished = {\url{https://quantum.cloud.ibm.com/computers}}
}

@article{Arute2019,
  author = {F. Arute and others},
  title = {{Quantum supremacy using a programmable superconducting processor}},
  year = {2019},
  journal = {Nature},
  volume = {574},
  pages = {505--510},
  doi = {10.1038/s41586-019-1666-5},
  eprint = {1910.11333},
  archivePrefix = {arXiv}
}

@article{Dalzell2024,
  author = {A. M. Dalzell and N. Hunter-Jones and F. G. S. L. Brand{\~a}o},
  title = {{Random quantum circuits transform local noise into global white noise}},
  year = {2024},
  journal = {Communications in Mathematical Physics},
  volume = {405},
  doi = {10.1007/s00220-024-04958-z},
  eprint = {2111.14907},
  archivePrefix = {arXiv}
}

@article{Fefferman2024,
  author = {B. Fefferman and S. Ghosh and M. Gullans and K. Kuroiwa and K. Sharma},
  title = {{Effect of non-unital noise on random circuit sampling}},
  year = {2024},
  journal = {PRX Quantum},
  volume = {5},
  pages = {030317},
  doi = {10.1103/PRXQuantum.5.030317},
  eprint = {2306.16659},
  archivePrefix = {arXiv}
}

@article{Urbanek2021,
  author = {M. Urbanek and B. Nachman and V. R. Pascuzzi and A. He and C. W. Bauer and W. A. de Jong},
  title = {{Mitigating depolarizing noise on quantum computers with noise-estimation circuits}},
  year = {2021},
  journal = {Physical Review Letters},
  volume = {127},
  pages = {270502},
  doi = {10.1103/PhysRevLett.127.270502},
  eprint = {2103.08591},
  archivePrefix = {arXiv}
}

@article{Vovrosh2021,
  author = {J. Vovrosh and K. E. Khosla and S. Greenaway and C. Self and M. S. Kim and J. Knolle},
  title = {{Simple mitigation of global depolarizing errors in quantum simulations}},
  year = {2021},
  journal = {Physical Review E},
  volume = {104},
  pages = {035309},
  doi = {10.1103/PhysRevE.104.035309},
  eprint = {2101.01690},
  archivePrefix = {arXiv}
}

@article{Bravyi2021,
  author = {S. Bravyi and S. Sheldon and A. Kandala and D. C. McKay and J. M. Gambetta},
  title = {{Mitigating measurement errors in multiqubit experiments}},
  year = {2021},
  journal = {Physical Review A},
  volume = {103},
  pages = {042605},
  doi = {10.1103/PhysRevA.103.042605},
  eprint = {2006.14044},
  archivePrefix = {arXiv}
}

@article{Nation2021,
  author = {P. D. Nation and H. Kang and N. Sundaresan and J. M. Gambetta},
  title = {{Scalable mitigation of measurement errors on quantum computers}},
  year = {2021},
  journal = {PRX Quantum},
  volume = {2},
  pages = {040326},
  doi = {10.1103/PRXQuantum.2.040326},
  eprint = {2108.12518},
  archivePrefix = {arXiv}
}

@article{Sarovar2020,
  author = {M. Sarovar and T. Proctor and K. Rudinger and K. Young and E. Nielsen and R. Blume-Kohout},
  title = {{Detecting crosstalk errors in quantum information processors}},
  year = {2020},
  journal = {Quantum},
  volume = {4},
  pages = {321},
  doi = {10.22331/q-2020-09-03-321},
  eprint = {1908.09855},
  archivePrefix = {arXiv}
}

@misc{McKay2023,
  author = {D. C. McKay and others},
  title = {{Benchmarking quantum processor performance at scale}},
  year = {2023},
  eprint = {2311.05933},
  archivePrefix = {arXiv}
}

@article{Proctor2022,
  author = {T. Proctor and K. Rudinger and K. Young and E. Nielsen and R. Blume-Kohout},
  title = {{Measuring the capabilities of quantum computers}},
  year = {2022},
  journal = {Nature Physics},
  volume = {18},
  pages = {75--79},
  doi = {10.1038/s41567-021-01409-7},
  eprint = {2008.11294},
  archivePrefix = {arXiv}
}

@article{Babbush2018,
  author = {R. Babbush and C. Gidney and D. W. Berry and N. Wiebe and J. McClean and A. Paler and A. Fowler and H. Neven},
  title = {{Encoding electronic spectra in quantum circuits with linear T complexity}},
  year = {2018},
  journal = {Physical Review X},
  volume = {8},
  pages = {041015},
  doi = {10.1103/PhysRevX.8.041015},
  eprint = {1805.03662},
  archivePrefix = {arXiv}
}

@article{Vedral1996,
  author = {V. Vedral and A. Barenco and A. Ekert},
  title = {{Quantum networks for elementary arithmetic operations}},
  year = {1996},
  journal = {Physical Review A},
  volume = {54},
  pages = {147--153},
  doi = {10.1103/PhysRevA.54.147},
  eprint = {quant-ph/9511018},
  archivePrefix = {arXiv}
}

@misc{Qiskit2023,
  author = {{Qiskit contributors}},
  title = {{Qiskit: An open-source framework for quantum computing}},
  year = {2023},
  howpublished = {Zenodo},
  doi = {10.5281/zenodo.2573505}
}

@article{Dasgupta2024,
  author = {S. Dasgupta and T. S. Humble},
  title = {{Impact of unreliable devices on stability of quantum computations}},
  year = {2024},
  journal = {ACM Transactions on Quantum Computing},
  volume = {5},
  number = {4},
  pages = {22},
  doi = {10.1145/3682071},
  eprint = {2307.06833},
  archivePrefix = {arXiv}
}

@misc{Wu2026,
  author = {Z. Wu and others},
  title = {{Quantitative rules for parallel calibration and drift-resilient maintenance of large-scale superconducting quantum processors}},
  year = {2026},
  eprint = {2610.11477},
  archivePrefix = {arXiv}
}

@inproceedings{Grover1996,
  author = {L. K. Grover},
  title = {{A fast quantum mechanical algorithm for database search}},
  year = {1996},
  booktitle = {Proc. 28th Annual ACM Symposium on Theory of Computing (STOC)},
  pages = {212--219},
  doi = {10.1145/237814.237866},
  eprint = {quant-ph/9605043},
  archivePrefix = {arXiv}
}

@article{Boyer1998,
  author = {M. Boyer and G. Brassard and P. H{\o}yer and A. Tapp},
  title = {{Tight bounds on quantum searching}},
  year = {1998},
  journal = {Fortschritte der Physik},
  volume = {46},
  pages = {493--505},
  eprint = {quant-ph/9605034},
  archivePrefix = {arXiv}
}

@book{GelmanHill2007,
  author    = {Gelman, Andrew and Hill, Jennifer},
  title     = {Data Analysis Using Regression and Multilevel/Hierarchical Models},
  publisher = {Cambridge University Press},
  address   = {Cambridge},
  year      = {2007}
}

@article{Bates2015,
  author  = {Bates, Douglas and M{\"a}chler, Martin and Bolker, Ben and Walker, Steve},
  title   = {Fitting Linear Mixed-Effects Models Using {lme4}},
  journal = {Journal of Statistical Software},
  volume  = {67},
  number  = {1},
  pages   = {1--48},
  year    = {2015},
  doi     = {10.18637/jss.v067.i01}
}

@article{Holm1979,
  author  = {Holm, Sture},
  title   = {A Simple Sequentially Rejective Multiple Test Procedure},
  journal = {Scandinavian Journal of Statistics},
  volume  = {6},
  number  = {2},
  pages   = {65--70},
  year    = {1979}
}

@article{Sivarajah2020,
  author  = {S. Sivarajah and S. Dilkes and A. Cowtan and W. Simmons and A. Edgington and R. Duncan},
  title   = {{t$|$ket$\rangle$: a retargetable compiler for NISQ devices}},
  journal = {Quantum Science and Technology},
  volume  = {6},
  number  = {1},
  pages   = {014003},
  year    = {2020},
  doi     = {10.1088/2058-9565/ab8e92},
  eprint  = {2003.10611},
  archivePrefix = {arXiv}
}

@article{Boixo2018,
  author = {S. Boixo and S. V. Isakov and V. N. Smelyanskiy and R. Babbush and N. Ding and Z. Jiang and M. J. Bremner and J. M. Martinis and H. Neven},
  title = {{Characterizing quantum supremacy in near-term devices}},
  year = {2018},
  journal = {Nature Physics},
  volume = {14},
  pages = {595--600},
  doi = {10.1038/s41567-018-0124-x},
  eprint = {1608.00263},
  archivePrefix = {arXiv}
}

@article{NationTreinish2023,
  author = {P. D. Nation and M. Treinish},
  title = {{Suppressing quantum circuit errors due to system variability}},
  year = {2023},
  journal = {PRX Quantum},
  volume = {4},
  pages = {010327},
  doi = {10.1103/PRXQuantum.4.010327},
  eprint = {2209.15512},
  archivePrefix = {arXiv}
}

@article{AbuGhanem2025,
  author = {M. AbuGhanem},
  title = {{IBM quantum computers: evolution, performance, and future directions}},
  year = {2025},
  journal = {The Journal of Supercomputing},
  volume = {81},
  pages = {687},
  doi = {10.1007/s11227-025-07047-7}
}

@misc{Crichigno2026,
  author = {M. Crichigno and S. Flammia},
  title = {{Automating quantum circuit optimization with AI agents}},
  year = {2026},
  eprint = {2610.31352},
  archivePrefix = {arXiv}
}

@misc{Gu2026,
  author = {A. Gu and A. H. Kemeny and S. F. Yelin and M. D. Lukin},
  title = {{Discovering state-of-the-art quantum circuits with large language models}},
  year = {2026},
  eprint = {2610.22367},
  archivePrefix = {arXiv}
}

@misc{Khattar2026,
  author = {T. Khattar and N. C. Rubin and C. Gidney and M. Broughton and G. H. Low and R. Babbush},
  title = {{Leveraging verifiable structure in quantum circuits to find more efficient compilations with agentic AI}},
  year = {2026},
  eprint = {2610.23832},
  archivePrefix = {arXiv}
}

@misc{Liaqat2026,
  author = {A. Liaqat and A. Darwish and S. DiAdamo and D. Holme and K. McDowall and E. Sahin and N. Mohseni and G. Cortiana and C. O'Meara},
  title = {{Scaling quantum optimization to the thousand-qubit scale with distributed quantum sampling}},
  year = {2026},
  eprint = {2610.10772},
  archivePrefix = {arXiv},
  doi = {10.48550/arXiv.2610.10772}
}

@article{Beck2024,
  author = {T. Beck and A. Baroni and R. Bennink and G. Buchs and E. A. Coello P{\'e}rez and M. Eisenbach and R. Ferreira da Silva and M. Gopalakrishnan Meena and K. Gottiparthi and P. Groszkowski and T. S. Humble and R. Landfield and K. Maheshwari and S. Oral and M. A. Sandoval and A. Shehata and I.-S. Suh and C. Zimmer},
  title = {Integrating quantum computing resources into scientific {HPC} ecosystems},
  journal = {Future Gener. Comput. Syst.},
  volume = {161},
  pages = {11--25},
  year = {2024},
  doi = {10.1016/j.future.2024.06.058}
}

@misc{JavadiAbhari2024,
  author = {A. Javadi-Abhari and M. Treinish and K. Krsulich and C. J. Wood and J. Lishman and J. Gacon and S. Martiel and P. D. Nation and L. S. Bishop and A. W. Cross and B. R. Johnson and J. M. Gambetta},
  title = {Quantum computing with {Qiskit}},
  year = {2024},
  howpublished = {arXiv:2405.08810 [quant-ph]},
  doi = {10.48550/arXiv.2405.08810}
}

@article{Li2024Quarl,
  author = {Z. Li and J. Peng and Y. Mei and S. Lin and Y. Wu and O. Padon and Z. Jia},
  title = {{Quarl: A learning-based quantum circuit optimizer}},
  journal = {Proceedings of the ACM on Programming Languages},
  volume = {8},
  number = {OOPSLA1},
  pages = {114},
  year = {2024},
  doi = {10.1145/3649831},
  eprint = {2307.10120},
  archivePrefix = {arXiv}
}

@misc{QMill2025,
  author = {{QMill Oy}},
  title = {{Data for quantum circuit compression based on machine learning (IBM Eagle gate set)}},
  year = {2025},
  howpublished = {Zenodo, version 1.0. Licence CC BY-NC 4.0},
  doi = {10.5281/zenodo.17293975}
}

@misc{Sharma2026,
  author = {M. Sharma and H. C. Lau},
  title = {{From circuits to hardware: Benchmarking standard and qubit-efficient quantum optimization on real hardware}},
  year = {2026},
  eprint = {2607.11637},
  archivePrefix = {arXiv}
}

@misc{Kundu2026,
  author = {A. Kundu and A. Sarkar and P. Tiwari and S. Feld},
  title = {{Reinforcement learning for quantum circuit optimization: A review}},
  year = {2026},
  howpublished = {\url{https://openreview.net/forum?id=h6w1j1fjeZ}},
  note = {Manuscript submitted for publication}
}

@misc{BQSKit2021,
  author       = {E. Younis and C. C. Iancu and W. Lavrijsen and M. Davis and E. Smith},
  title        = {{Berkeley Quantum Synthesis Toolkit (BQSKit) v1}},
  howpublished = {Computer software, Lawrence Berkeley National Laboratory},
  year         = {2021},
  doi          = {10.11578/dc.20210603.2},
  note         = {\url{https://github.com/BQSKit/bqskit}}
}

@inproceedings{Xu2025GUOQ,
  author    = {A. Xu and A. Molavi and S. Tannu and A. Albarghouthi},
  title     = {{Optimizing quantum circuits, fast and slow}},
  booktitle = {Proc. ASPLOS},
  pages     = {777--793},
  year      = {2025},
  doi       = {10.1145/3669940.3707240},
  eprint    = {2411.04104},
  archivePrefix = {arXiv}
}

@misc{VQuESTZenodo,
  author       = {Searles, Thomas A. and DeSouza, Thomas and Glasser, Ryan Thomas},
  title        = {{VQuEST: Supplementary material (data and code)}},
  howpublished = {Zenodo},
  year         = {2026},
  doi          = {10.5281/zenodo.24793244},
  url          = {https://doi.org/10.5281/zenodo.24793244}
}

@inproceedings{Wille2008,
  author = {R. Wille and D. Gro{\ss}e and L. Teuber and G. W. Dueck and R. Drechsler},
  title = {{RevLib: An online resource for reversible functions and reversible circuits}},
  year = {2008},
  booktitle = {Proc. 38th IEEE International Symposium on Multiple-Valued Logic (ISMVL)},
  pages = {220--225},
  doi = {10.1109/ISMVL.2008.43}
}

@article{Zulehner2019,
  author = {A. Zulehner and A. Paler and R. Wille},
  title = {{An efficient methodology for mapping quantum circuits to the IBM QX architectures}},
  year = {2019},
  journal = {IEEE Transactions on Computer-Aided Design of Integrated Circuits and Systems},
  volume = {38},
  number = {7},
  pages = {1226--1236},
  doi = {10.1109/TCAD.2018.2846658},
  eprint = {1712.04722},
  archivePrefix = {arXiv}
}

@misc{chen2026zxrl,
  author = {X. Chen and T. Zhang and Y. Wu and X. Li and L. Chen},
  title = {{End-to-end machine learning method of optimizing quantum circuit using ZX-calculus}},
  year = {2026},
  eprint = {2612.07437},
  archivePrefix = {arXiv}
}

@misc{Zhang2026LuWu,
  author = {T. Zhang and L. Chen and H. Zhai},
  title = {{An efficient, universal and scalable quantum circuit optimizer}},
  year = {2026},
  eprint = {2612.04231},
  archivePrefix = {arXiv}
}

\end{document}